\documentclass[preprintnumbers,superscriptaddress,amsmath,amssymb,twocolumn]{revtex4-2}
\usepackage{float}
\usepackage{graphicx}
\usepackage{dcolumn}
\usepackage{bm}
\usepackage{epstopdf}
\usepackage{xcolor}
\usepackage{textcomp}
\usepackage{soul}
\usepackage{csquotes}
\usepackage{amsbsy}
\usepackage{amssymb}
\usepackage{mathrsfs} 
\usepackage{amsmath}
\usepackage{bigints} 
\usepackage{amsthm,amssymb} 
\usepackage[utf8]{inputenc}
\usepackage[shortlabels]{enumitem}
\usepackage{float}
\usepackage{mathrsfs,bigints,mathtools,dsfont}
\usepackage[colorlinks=true,linkcolor=blue,citecolor=blue]{hyperref}%
\usepackage[toc]{appendix}
\usepackage{lineno}

\begin{document}

\title{Robustness of synchronized topological signals in higher-order Kuramoto dynamics}

\author{Palash Kumar Pal}\affiliation{Physics and Applied Mathematics Unit, Indian Statistical Institute, 203 B. T. Road, Kolkata 700108, India}
\author{Dibakar Ghosh}\email{dibakar@isical.ac.in}
\affiliation{Physics and Applied Mathematics Unit, Indian Statistical Institute, 203 B. T. Road, Kolkata 700108, India}	
\begin{abstract}
Synchronization in higher-order networks is shaped by interactions that extend beyond pairwise connections. Despite growing interest in synchronization in higher-order networks, the robustness of synchronized topological signals against external perturbations has remained unexplored. Here, we investigate the robustness of phase-locked states in a higher-order Kuramoto model defined on the links of an oriented simplicial complex. Rather than characterizing synchronization through the edge phases themselves, we consider the projected down-link and up-link phase signals associated with the lower- and higher-dimensional interactions. We develop a linear response framework for perturbations around the synchronized state and introduce performance measures that quantify the deviation of these projected signals from their synchronized configurations. Using random two-dimensional simplicial complexes generated by a configuration model with scale-free generalized degree distributions, we examine robustness under both temporally correlated stochastic perturbations and localized finite-duration box perturbations. We find a strikingly contrasting dependence on the degree-distribution exponent: increasing the exponent enhances the robustness of the down-link signal while reducing that of the up-link signal. This opposite response reveals a topology-dependent trade-off between the robustness of lower- and higher-order synchronization.
\end{abstract}

\maketitle

\section{Introduction}

Synchronization is one of the most fundamental collective phenomena observed in nature and engineering, arising in systems ranging from neuronal and biological networks to power grids, chemical oscillators, and social interactions \cite{synchronization1,synchronization2,abarbanel1996synchronisation,cao2006adaptive,taylor2009dynamical,nishikawa2015comparative,morales2017global,dikker2017brain}. The Kuramoto model has become the canonical framework for investigating synchronization transitions in populations of coupled phase oscillators and has provided profound insights into the interplay between network structure and collective dynamics \cite{acebron2005kuramoto,ha2010complete,dong2013synchronization,rodrigues2016kuramoto}. Over the past decades, extensive research has explored synchronization on complex networks, revealing how structural properties such as degree heterogeneity, modularity, assortativity, and community organization influence the onset and stability of synchronized states \cite{wu2007synchronization,motter2005enhancing,chavez2006degree,arenas2007synchronization}.

\par Despite these advances, most existing studies are based on pairwise interactions represented by graphs. However, many real-world systems involve interactions among more than two constituents simultaneously. Examples include group communication in social systems, multi-protein interactions in biological systems, ecological networks, coauthorship networks, and higher-order interactions in brain networks \cite{battiston2020networks,bianconi2021higher,battiston2021physics,majhi2022dynamics,cencetti2021temporal,pal2023desynchrony,alvarez2021evolutionary,bick2023higher,kurkin2024beyond,pal2024global,iacopini2024temporal,majhi2025patterns}. These systems are more naturally represented by hypergraphs or simplicial complexes, where interactions occur not only between pairs of nodes but also among groups of nodes through the hyperedges or higher-dimensional simplices such as triangles, tetrahedra \cite{battiston2020networks,bianconi2021higher}, and their higher-dimensional counterparts. The mathematical description of the dynamics of topological signals defined on these simplices has stimulated the development of higher-order network theory \cite{millan2020explosive,ghorbanchian2021higher,carletti2023global,giambagli2022diffusion,arnaudon2022connecting,nurisso2024unified,calmon2023dirac,calmon2023local,torres2020simplicial,krishnagopal2023topology,gong2024higher,muolo2024three,schaub2021signal,barbarossa2020topological,ziegler2022balanced,pal2026synchronization}, with tools from algebraic topology, including incidence matrices and Hodge Laplacians, providing a natural framework for analyzing topological interactions across different simplex dimensions.

\par Recently, higher-order generalizations of the Kuramoto model have attracted considerable attention as paradigmatic models for synchronization in higher-order networks \cite{millan2020explosive,ghorbanchian2021higher}. Unlike the classical Kuramoto model, where oscillator phases are assigned to nodes, higher-order Kuramoto dynamics can be formulated on links or higher-dimensional simplices, leading to the synchronization of topological signals rather than node phases. In particular, for link dynamics on oriented simplicial complexes, synchronization is characterized by the down-link and up-link phase signals associated with the incidence structure of the simplicial complex. Several studies have investigated synchronization transitions, explosive synchronization, adaptive coupling, and the effects of simplicial topology on collective dynamics, demonstrating that higher-order network topology generates qualitatively new synchronization phenomena that have no analog in ordinary networks.

\par While the existence and stability of synchronized topological signals are now relatively well understood, considerably less attention has been devoted to their robustness under external perturbations \cite{wang2002synchronization,ravoori2011robustness,tyloo2018robustness}. In practical systems, synchronized states are continuously subjected to disturbances arising from fluctuations in intrinsic frequencies, environmental noise, or external forcing. For oscillator networks, the robustness of synchronized states has been successfully characterized using linear response theory, where perturbations around a stable synchronized state are related to the spectral properties of the weighted graph Laplacian \cite{tyloo2018robustness}. This framework has led to the introduction of generalized Kirchhoff indices, providing compact topological descriptors that quantify the susceptibility of synchronized states to different classes of perturbations. Nevertheless, these developments are restricted to pairwise interaction networks and cannot be directly extended to higher-order systems because synchronization occurs in fundamentally different topological variables.

\par The present work addresses this gap by developing a robustness theory for higher-order synchronization on oriented simplicial complexes. We consider the higher-order Kuramoto model defined on links and investigate the response of synchronized up-link and down-link phase signals to perturbations of the intrinsic frequency vector. Linearizing the dynamics around a synchronized fixed point yields a weighted Hodge Laplacian governing the evolution of perturbations. Since the synchronized observable is the down-link phase rather than the edge phase itself, we introduce performance measures based on deviations of the down-link signal, providing a natural generalization of robustness measures employed for network synchronization. We demonstrate how the higher-order topology of simplicial complexes determines the resilience of synchronized topological signals.

\par The remainder of the paper is organized as follows. In Sec.~\ref{model}, we introduce the higher-order Kuramoto model on oriented simplicial complexes and describe the synchronized fixed point together with the associated topological signals. Section~\ref{theory} develops the linear response theory governing perturbation dynamics. In Sec.~\ref{measure}, we introduce performance measures for synchronized down-link and up-link signals. Numerical validations and discussions of the influence of simplicial topology on synchronization robustness are presented in Sec.~\ref{result}. Finally, Sec.~\ref{conclusion} summarizes the main conclusions and outlines possible directions for future research.

\section{Model and synchronized state}\label{model}
We consider an oriented two-dimensional simplicial complex consisting of $N_0$ nodes, $N_1$ links, and $N_2$ triangles. The topology of the simplicial complex is completely characterized by the node-link and link-triangle incidence matrices, denoted by $B_1\in\mathbb{R}^{N_0\times N_1}$ and $B_2\in\mathbb{R}^{N_1\times N_2}$, respectively. The entries of these matrices belong to the set $\{0,-1,+1\}$ according to the orientation of the simplices and satisfy the topological identity
\begin{equation}
B_1B_2=0,
\label{eq:boundary}
\end{equation}
which expresses the fundamental topological principle that the boundary of a boundary is empty \cite{millan2020explosive,ghorbanchian2021higher}.

Unlike the classical Kuramoto model, where phase oscillators are associated with nodes, we assign a phase variable to each oriented link of the simplicial complex. The dynamical state of the system is therefore described by the edge-phase vector $\phi=(\phi_1,\phi_2,\ldots,\phi_{N_1})^{T},$ whose evolution is governed by the higher-order Kuramoto model
\begin{equation}
\dot{\phi}
=
\hat{\omega}
-
\sigma B_1^{T}\sin(B_1\phi)
-
\sigma B_2\sin(B_2^{T}\phi),
\label{eq:hokm}
\end{equation}
where $\hat{\omega}\in\mathbb{R}^{N_1}$ is the vector of intrinsic frequencies defined on the links and $\sigma>0$ denotes the coupling strength. The first coupling term describes interactions through adjacent nodes (lower adjacency), whereas the second term represents interactions mediated by adjacent triangles (upper adjacency). Together, these terms incorporate the influence of both lower- and higher-dimensional simplices on the edge dynamics.
\par The intrinsic frequency vector $\hat{\omega}$, defined on the links of the simplicial complex, admits a Hodge decomposition into gradient, curl, and harmonic components. So, we can write $\hat{\omega}
=
\hat{\omega}_{\mathrm{g}}
+
\hat{\omega}_{\mathrm{h}}
+
\hat{\omega}_{\mathrm{c}}$,
where $\hat{\omega}_{\mathrm{g}}$, $\hat{\omega}_{\mathrm{h}}$, and $\hat{\omega}_{\mathrm{c}}$ denote the gradient, harmonic, and curl components, respectively. The coupling terms in Eq. \eqref{eq:hokm}, involving $B_1^{T}$ and $B_2$, belong to the gradient and curl subspaces, respectively. Hence, these terms have no component in the harmonic subspace, which is orthogonal to both subspaces. As a result, the harmonic component of the intrinsic frequency vector cannot be balanced by the coupling interactions and would prevent the existence of a phase-locked equilibrium if it is nonzero. We therefore impose $\hat{\omega}_h=0$, restricting the intrinsic frequency vector to the sum of the gradient and curl subspaces. This assumption ensures compatibility with the coupling structure and allows us to investigate the robustness of synchronized topological signals around a phase-locked equilibrium.

Throughout this work, we consider intrinsic frequency vectors with a vanishing harmonic component, $\hat{\omega}_{\mathrm{h}}=\mathbf{0},$
so that $\hat{\omega}$ belongs entirely to the direct sum of the gradient and curl subspaces. The numerical method for generating a harmonic-component-free frequency distribution is given in Appendix \ref{app:hodge_projection}. Under this condition, sufficiently strong coupling drives the system toward a stable equilibrium satisfying $\dot{\phi}=0.$

\begin{figure*}[!ht]
\centering
\includegraphics[width=\linewidth]{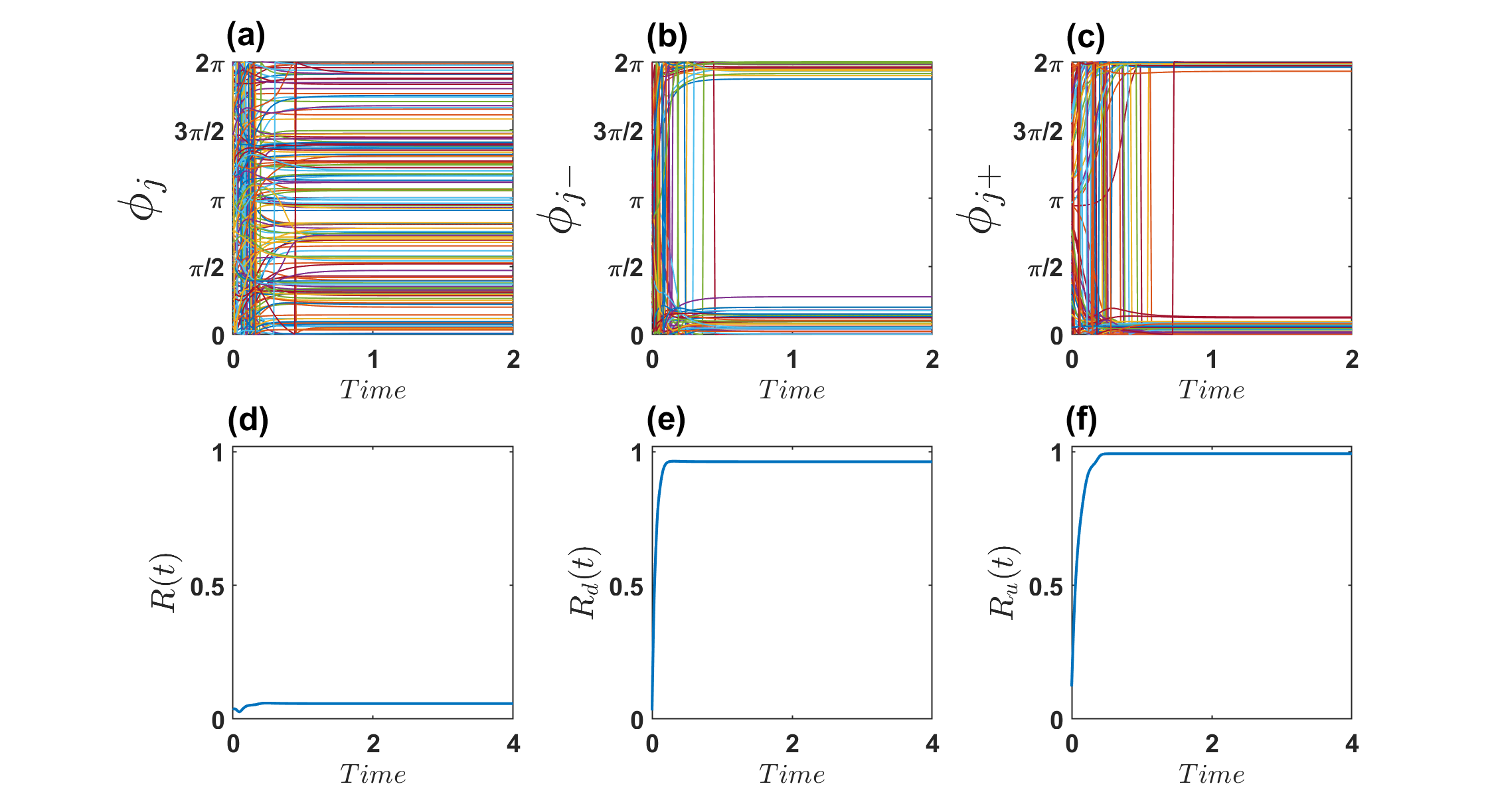}
\caption{\textbf{Synchronization transition of edge phases and projected topological signals.}
The upper panels show the time evolution of (a) the edge phases, $\phi_j(t)$, (b) the down-link phases, $\phi_{j-}(t)$, and (c) the up-link phases, $\phi_{j+}(t)$. The lower panels display the corresponding order parameters for (d) the edge phases, (e) the down-link phases, and (f) the up-link phases. The higher-order network topology is a configuration model of a random-oriented two-dimensional simplicial complex with $N_0=50$ nodes, the power-law exponent $\gamma=2.8$, and the minimum generalized degree of a node is $m=2$.}
\label{fig:sync}
\end{figure*}

Although the edge phases converge to stationary values, their equilibrium distribution generally spans the entire interval $[0,2\pi)$ (see Fig.~\ref{fig:sync}(a)) and therefore does not exhibit phase locking in the conventional Kuramoto sense.

To characterize synchronization in higher-order dynamics, we introduce the projected topological signals $\phi_-=B_1\phi,$ and $\phi_+=B_2^{T}\phi,$ which represent the down-link and up-link phase signals, respectively.

The evolution equations for these projected topological signals follow directly from Eq.~(\ref{eq:hokm}). Multiplying Eq.~(\ref{eq:hokm}) by $B_1$ from the left gives
\begin{align}
\dot{\phi}_-
&=
B_1\hat{\omega}
-
\sigma B_1B_1^{T}\sin(B_1\phi)
-
\sigma B_1B_2\sin(B_2^{T}\phi).
\end{align}
Using the topological identity (\ref{eq:boundary}) together with the definition $\phi_-=B_1\phi$, we obtain
\begin{equation}
\dot{\phi}_-
=
B_1\hat{\omega}
-
\sigma
B_1B_1^{T}
\sin(\phi_-).
\label{eq:down}
\end{equation}

Similarly, multiplying Eq.~(\ref{eq:hokm}) by $B_2^{T}$ yields
\begin{align}
\dot{\phi}_+
&=
B_2^{T}\hat{\omega}
-
\sigma B_2^{T}B_1^{T}\sin(B_1\phi)
-
\sigma B_2^{T}B_2\sin(B_2^{T}\phi).
\end{align}

Since $B_2^{T}B_1^{T}=(B_1B_2)^T=0$ according to the identity \eqref{eq:boundary}, the above equation reduces to
\begin{equation}
\dot{\phi}_+
=
B_2^{T}\hat{\omega}
-
\sigma
B_2^{T}B_2
\sin(\phi_+).
\label{eq:up}
\end{equation}

Equations~(\ref{eq:down}) and (\ref{eq:up}) show that the projected topological signals evolve independently through the down- and up-Laplacian operators, respectively. Unlike the edge phases, these projected signals converge to phase-locked synchronized states (see Figs. \ref{fig:sync}(b,c), remaining localized around stationary values determined by the intrinsic frequencies and the simplicial topology.

Let $\phi_0$ denote the stable equilibrium of Eq.~(\ref{eq:hokm}) satisfying
\begin{equation}
\hat{\omega}_0
=
\sigma B_1^{T}\sin(B_1\phi_0)
+
\sigma B_2\sin(B_2^{T}\phi_0).
\end{equation}

The corresponding synchronized projected up and down topological signals are
\begin{equation*}
\phi_{-,0}=B_1\phi_0,\,\phi_{+,0}=B_2^{T}\phi_0.
\end{equation*}
Figure \ref{fig:sync} illustrates the distinct synchronization behavior of the edge phases and their projected topological signals. As the coupling strength increases, the edge phases $\phi_j(t)$ in Fig.~\ref{fig:sync}(a) do not exhibit a clear phase-coherent state, with the individual phases remaining broadly distributed. In contrast, the projected down-link phases $\phi_{j-}(t)$ and up-link phases $\phi_{j+}(t)$ shown in Figs.\ref{fig:sync}(b) and \ref{fig:sync}(c), respectively, converge toward stationary configurations, indicating the emergence of phase-locked synchronization in the projected topological signals. This distinction is further confirmed by the corresponding order parameters in Figs.~\ref{fig:sync}(d-f). While the order parameter associated with the edge phases remains relatively small, those corresponding to the down-link and up-link phases increase toward unity as the coupling strength becomes sufficiently large. These results demonstrate that synchronization in the higher-order Kuramoto model is more naturally characterized by projected topological signals rather than by the edge phases themselves. Figure \ref{fig:sync} therefore establishes the synchronized state around which the subsequent linear-response and robustness analyses are performed.
\par In this work, our primary objective is to investigate the robustness of these synchronized topological signals against external perturbations. Since $\phi_-$ and $\phi_+$ constitute the natural observables describing synchronization on the lower and upper adjacency structures of the simplicial complex, respectively, robustness will be quantified through the response of these projected signals to perturbations of the intrinsic frequency vector. In the following section, we perturb the synchronized equilibrium and derive the corresponding linear response equations governing the evolution of the projected topological signals.

\section{Linear response theory and perturbation dynamics}\label{theory}

To investigate the robustness of the synchronized topological signals, we examine the response of the higher-order Kuramoto model to small perturbations around the synchronized equilibrium. Since the dynamics can be formulated either in terms of the original edge-phase variables or the projected topological signals, we derive the corresponding linear response equations in both representations. The first formulation provides the linearization of the original higher-order Kuramoto model, whereas the second yields the perturbation dynamics of the projected variables that directly characterize synchronization.

\subsection{Perturbation of the equilibrium edge-phase dynamics}

Let $\phi_0$ denote the stable equilibrium of Eq.~(\ref{eq:hokm}) satisfying
\begin{equation}
\hat{\omega}_0
=
\sigma B_1^{T}\sin(B_1\phi_0)
+
\sigma B_2\sin(B_2^{T}\phi_0).
\label{eq:fp}
\end{equation}

We perturb both the intrinsic frequency vector and the equilibrium edge phases according to
\begin{equation}
\hat{\omega}(t)
=
\hat{\omega}_0
+
\delta\hat{\omega}(t),
\label{eq:omega_pert}
\end{equation}
and
\begin{equation}
\phi(t)
=
\phi_0
+
\delta\phi(t),
\label{eq:phi_pert}
\end{equation}

where $\delta\hat{\omega}(t)$ and $\delta\phi(t)$ are assumed to be sufficiently small.

Substituting Eqs.~(\ref{eq:omega_pert}) and (\ref{eq:phi_pert}) into Eq.~(\ref{eq:hokm}) gives
\begin{align}
\delta\dot{\phi}
=&\,
\hat{\omega}_0+\delta\hat{\omega}
-\sigma B_1^T
\sin\!\left[B_1(\phi_0+\delta\phi)\right]
\nonumber\\
&
-\sigma B_2
\sin\!\left[B_2^T(\phi_0+\delta\phi)\right].
\label{eq:expand0}
\end{align}

Using the first-order Taylor expansion,
$\sin(x+\delta x)
=
\sin x
+
\cos x\,\delta x
+
\mathcal{O}(\delta x^2),$ the nonlinear coupling terms become
\begin{align*}
\sin\!\left[B_1(\phi_0+\delta\phi)\right]
&\approx
\sin(B_1\phi_0)
+
D_1B_1\delta\phi,
\\
\sin\!\left[B_2^T(\phi_0+\delta\phi)\right]
&\approx
\sin(B_2^T\phi_0)
+
D_2B_2^T\delta\phi,
\end{align*}

where \begin{equation*}
D_1
=
\operatorname{diag}
\!\left[
\cos(B_1\phi_0)
\right],\, D_2
=
\operatorname{diag}
\!\left[
\cos(B_2^T\phi_0)
\right]
\end{equation*}

are diagonal matrices evaluated at the synchronized equilibrium.

Substituting these expressions into Eq.~(\ref{eq:expand0}) and using the equilibrium condition (\ref{eq:fp}), the zeroth-order terms cancel identically, leaving only the first-order perturbation terms,
\begin{equation}
\delta\dot{\phi}
=
\delta\hat{\omega}
-
\sigma
\left(
B_1^TD_1B_1
+
B_2D_2B_2^T
\right)
\delta\phi.
\label{eq:linear_edge}
\end{equation}

Equation~(\ref{eq:linear_edge}) governs the evolution of infinitesimal perturbations around the synchronized equilibrium of the higher-order Kuramoto model. The linear operator
\begin{equation}
\mathcal{L}_{\rm H}
=
B_1^TD_1B_1
+
B_2D_2B_2^T,
\label{eq:weighted_hodge}
\end{equation}

is the Jacobian of the higher-order Kuramoto dynamics evaluated at the synchronized state. It may be regarded as a weighted first-order Hodge Laplacian, where the weights are determined by the local phase differences at equilibrium through the matrices $D_1$ and $D_2$.

Introducing Eq.~(\ref{eq:weighted_hodge}), the perturbation equation assumes the compact form
\begin{equation}
\delta\dot{\phi}
=
\delta\hat{\omega}
-
\sigma
\mathcal{L}_{\rm H}
\delta\phi.
\label{eq:compact_edge}
\end{equation}

The perturbation dynamics derived above describe the response of the edge-phase vector to small perturbations of the intrinsic frequency vector. However, as discussed in Sec.~II, synchronization in the higher-order Kuramoto model is naturally characterized by the projected topological signals rather than by the edge phases themselves. It is therefore convenient to project the perturbation dynamics onto the down-link and up-link subspaces.

The perturbations of the projected topological signals are defined by
\begin{equation}
\delta\phi_-
=
B_1\delta\phi,
\qquad
\delta\phi_+
=
B_2^{T}\delta\phi.
\label{eq:projected_perturbations}
\end{equation}

Differentiating Eq.~(\ref{eq:projected_perturbations}) with respect to time and substituting the linearized edge-phase dynamics, Eq.~(\ref{eq:compact_edge}), we obtain
\begin{align}
\delta\dot{\phi}_-
&=
B_1\delta\hat{\omega}
-
\sigma
B_1B_1^{T}D_1\delta\phi_-,
\label{eq:delta_phi_minus}
\end{align}

where the identity $B_1B_2=0$ has been used.

Similarly,
\begin{align}
\delta\dot{\phi}_+
&=
B_2^{T}\delta\hat{\omega}
-
\sigma
B_2^{T}B_2D_2\delta\phi_+,
\label{eq:delta_phi_plus}
\end{align}

where we have used $B_2^{T}B_1^{T}=(B_1B_2)^T=0$ by the identity \eqref{eq:boundary}.

Equations~(\ref{eq:delta_phi_minus}) and (\ref{eq:delta_phi_plus}) constitute the linear response equations governing perturbations of the synchronized down-link and up-link topological signals. These projected perturbation dynamics form the basis for the robustness analysis presented in the following section.

\subsection{Direct perturbation of the projected topological signals}

The perturbation equations derived in the previous subsection were obtained by first linearizing the higher-order Kuramoto dynamics and subsequently projecting the perturbations onto the down-link and up-link subspaces. An equivalent formulation can be obtained by directly perturbing the projected topological signal dynamics, which provides a more natural description of the robustness problem since synchronization is characterized by these projected observables.

The synchronized projected topological signals satisfy
\begin{equation}
\dot{\phi}_{-}
=B_1\hat{\omega}
-\sigma
B_1B_1^{T}
\sin(\phi_{-}),
\label{eq:proj_down}
\end{equation}

and
\begin{equation}
\dot{\phi}_{+}
=B_2^{T}\hat{\omega}
-\sigma
B_2^{T}B_2
\sin(\phi_{+}).
\label{eq:proj_up}
\end{equation}

Let the equilibrium projected frequency vectors be
\begin{equation*}
\hat{\omega}_{-,0}
=
B_1\hat{\omega}_0,
\qquad
\hat{\omega}_{+,0}
=
B_2^{T}\hat{\omega}_0,
\end{equation*}

and perturb them according to
\begin{equation}
\hat{\omega}_{-}(t)
=
\hat{\omega}_{-,0}
+
\delta\hat{\omega}_{-}(t),
\end{equation}

and
\begin{equation}
\hat{\omega}_{+}(t)
=
\hat{\omega}_{+,0}
+
\delta\hat{\omega}_{+}(t),
\end{equation}

where
\[
\delta\hat{\omega}_{-}
=
B_1\delta\hat{\omega},
\qquad
\delta\hat{\omega}_{+}
=
B_2^{T}\delta\hat{\omega}.
\]

Similarly, the projected topological signals are perturbed as
\begin{equation}
\phi_{\pm}(t)
=
\phi_{\pm,0}
+
\delta\phi_{\pm}(t),
\end{equation}

where
\[
\phi_{-,0}=B_1\phi_0,
\qquad
\phi_{+,0}=B_2^{T}\phi_0.
\]

Substituting these expressions into Eqs.~(\ref{eq:proj_down}) and (\ref{eq:proj_up}), and expanding the nonlinear terms to first order,
\[
\sin(x+\delta x)
=
\sin x
+
\cos x\delta x
+
\mathcal{O}(\delta x^2),
\]

the zeroth-order terms cancel owing to the equilibrium conditions,
\[
\hat{\omega}_{-,0}
=
\sigma
B_1B_1^{T}
\sin(\phi_{-,0}),
\]

and
\[
\hat{\omega}_{+,0}
=
\sigma
B_2^{T}B_2
\sin(\phi_{+,0}).
\]

Consequently, the perturbation dynamics reduce to
\begin{equation}
\delta\dot{\phi}_{-}
=\delta\hat{\omega}_{-}
-\sigma
B_1B_1^{T}
D_{-}
\delta\phi_{-},
\end{equation}

and
\begin{equation}
\delta\dot{\phi}_{+}
=\delta\hat{\omega}_{+}
-\sigma
B_2^{T}B_2
D_{+}
\delta\phi_{+},
\end{equation}

where \begin{equation*}
    D_{-}=\operatorname{diag}
\left[
\cos(\phi_{-,0})
\right],\qquad D_{+}
=\operatorname{diag}
\left[
\cos(\phi_{+,0})
\right].
\end{equation*}
Introducing the Jacobian operators
\begin{equation*}
\mathcal{J}_{-}
=
B_1B_1^{T}D_{-},
\qquad
\mathcal{J}_{+}
=
B_2^{T}B_2D_{+},
\end{equation*}

the linear response equations assume the compact form
\begin{equation}
\label{eq:down_box_per}
\delta\dot{\phi}_{-}
=\delta\hat{\omega}_{-}
-\sigma
\mathcal{J}_{-}
\delta\phi_{-},
\end{equation}

and
\begin{equation}
\label{eq:up_box_per}
\delta\dot{\phi}_{+}
=\delta\hat{\omega}_{+}
-\sigma
\mathcal{J}_{+}
\delta\phi_{+}.
\end{equation}

These equations are identical to those obtained in the previous subsection, demonstrating the equivalence between perturbing the original edge-phase dynamics and directly perturbing the projected topological signal dynamics. Since the projected topological signals constitute the synchronization observables of the higher-order Kuramoto model, the latter formulation provides the most natural starting point for the robustness analysis developed in the following section.

\section{Robustness measures}\label{measure}
To quantify the robustness of the synchronized topological signals against external perturbations, we introduce performance measures analogous to those proposed in Ref.~\cite{tyloo2018robustness}. Since the projected phase vectors contain a uniform mode that does not contribute to synchronization, we measure the perturbation relative to their instantaneous mean values.

For the down-link and up-link phase perturbations, the mean values are defined as
\begin{equation}
\Delta_{-}(t)
=
\frac{1}{N_0}
\sum_{j=1}^{N_0}
\delta\phi_{-,j}(t),
\end{equation}

and
\begin{equation}
\Delta_{+}(t)
=
\frac{1}{N_2}
\sum_{j=1}^{N_2}
\delta\phi_{+,j}(t),
\end{equation}
respectively.

The performance measure associated with the down-link synchronized signal is defined as
\begin{equation}
\mathcal{C}_{1,-}(T)
=
\sum_{j=1}^{N_0}
\int_{0}^{T}
\left|
\delta\phi_{-,j}(t)-\Delta_{-}(t)
\right|^{2}
dt,
\label{eq:C1minus}
\end{equation}

while that associated with the up-link synchronized signal is
\begin{equation}
\mathcal{C}_{1,+}(T)
=
\sum_{j=1}^{N_2}
\int_{0}^{T}
\left|
\delta\phi_{+,j}(t)-\Delta_{+}(t)
\right|^{2}
dt.
\label{eq:C1plus}
\end{equation}

The quantities $\mathcal{C}_{1,-}$ and $\mathcal{C}_{1,+}$ measure the cumulative deviation of the down-link and up-link phase perturbations from their respective mean values over the observation interval $[0,T]$. Smaller values of these measures correspond to a more robust synchronized state, indicating that the perturbations remain spatially localized around their mean values and decay rapidly following an external disturbance.

To quantify the dynamical response of the system, we further introduce a second performance measure based on the time derivative of the projected phase perturbations,
\begin{equation}
\mathcal{C}_{2,-}(T)
=
\int_{0}^{T}
\left|
\delta\dot{\phi}_{-}(t)-\dot{\Delta}_{-}(t)
\right|^{2}
dt,
\label{eq:C2minus}
\end{equation}

and
\begin{equation}
\mathcal{C}_{2,+}(T)
=
\int_{0}^{T}
\left|
\delta\dot{\phi}_{+}(t)-\dot{\Delta}_{+}(t)
\right|^{2}
dt.
\label{eq:C2plus}
\end{equation}

While the measures $(\mathcal{C}_{1,\pm})$ quantify the accumulated magnitude of the perturbations, the measures $(\mathcal{C}_{2,\pm})$ characterize the overall dynamical activity generated during the relaxation of the synchronized state. Together, these quantities provide complementary information regarding the robustness of the synchronized projected phases.

For perturbations acting over long time intervals, it is convenient to introduce the corresponding time-averaged performance measures,
\begin{equation}
\overline{\mathcal{C}}_{1,\pm}
=
\lim_{T\rightarrow\infty}
\frac{\mathcal{C}_{1,\pm}(T)}{T},
\end{equation}

and
\begin{equation}
\overline{\mathcal{C}}_{2,\pm}
=
\lim_{T\rightarrow\infty}
\frac{\mathcal{C}_{2,\pm}(T)}{T},
\end{equation}

provided that these limits exist.

In the following sections, Eqs.~(\ref{eq:C1minus})--(\ref{eq:C1plus}) are evaluated numerically by integrating the linear response equations derived in Sec.~III for different classes of perturbations of the intrinsic frequency vector. This enables a quantitative comparison of the robustness of synchronized down-link and up-link phases and reveals how the topology of the underlying simplicial complex influences their resilience against external perturbations.

\section{Results}\label{result}
In this section, we numerically investigate the robustness of the synchronized topological signals against external perturbations using the linear response equations derived in Sec.~III. The robustness is quantified through the performance measures $\mathcal{C}_{1,-}$ and $\mathcal{C}_{1,+}$ corresponding to the synchronized down-link and up-link topological signals, respectively.

As the underlying interaction structure, we consider a two-dimensional configuration model of simplicial complexes, which generates random simplicial complexes with a prescribed scale-free generalized degree distribution \cite{courtney2016generalized}. Throughout this work, the number of nodes is fixed to $N_0=50.$
The minimum generalized degree is set to $m=2,$ while the maximum number of backtracks or backtracking steps before restarting the matching procedure from an unmatched configuration is fixed to $N_x=15.$ Backtracking is allowed throughout the construction process by setting \(\mathrm{Avoid}=1\), which enables the algorithm to revisit previous matching decisions when necessary.
\\The topology of the simplicial complex is controlled through the exponent $\gamma_2$ of the generalized degree distribution. By varying $\gamma_2$, we systematically tune the heterogeneity of the higher-order interactions and investigate its influence on the robustness of the synchronized topological signals.

For each value of $\gamma_2$, ten independent realizations of the simplicial complex are generated. The synchronized equilibrium is first obtained by numerically integrating the higher-order Kuramoto model until all transient dynamics have decayed. Subsequently, the corresponding perturbation equations are solved using the synchronized state to construct the initial conditions, and the performance measures $\mathcal{C}_{1,-}$ and $\mathcal{C}_{1,+}$ are computed. Unless otherwise stated, all reported results represent averages over the ten independent network realizations.

To examine different classes of external perturbations, we consider two perturbation protocols. In the first, Gaussian white-noise perturbations are applied to the equilibrium edge-phase dynamics, corresponding to the formulation developed in Sec.~III~A. In the second, box perturbations are applied directly to the projected topological signal dynamics, following the formulation presented in Sec.~III~B. These two perturbation protocols probe complementary aspects of the robustness of synchronization and are discussed separately below.
\subsection{Robustness under noisy perturbations}

We first investigate the robustness of the synchronized topological signals against stochastic perturbations of the equilibrium dynamics. The perturbations are introduced according to the formulation developed in Sec.~III~A, where the intrinsic frequency vector is subjected to small time-dependent fluctuations about its equilibrium value. In the present work, these fluctuations are modeled by independent Ornstein--Uhlenbeck (OU) processes, which generate temporally correlated Gaussian noise with finite correlation time.
\begin{figure}[!ht]
    \centering
    \includegraphics[width=1.0\linewidth]{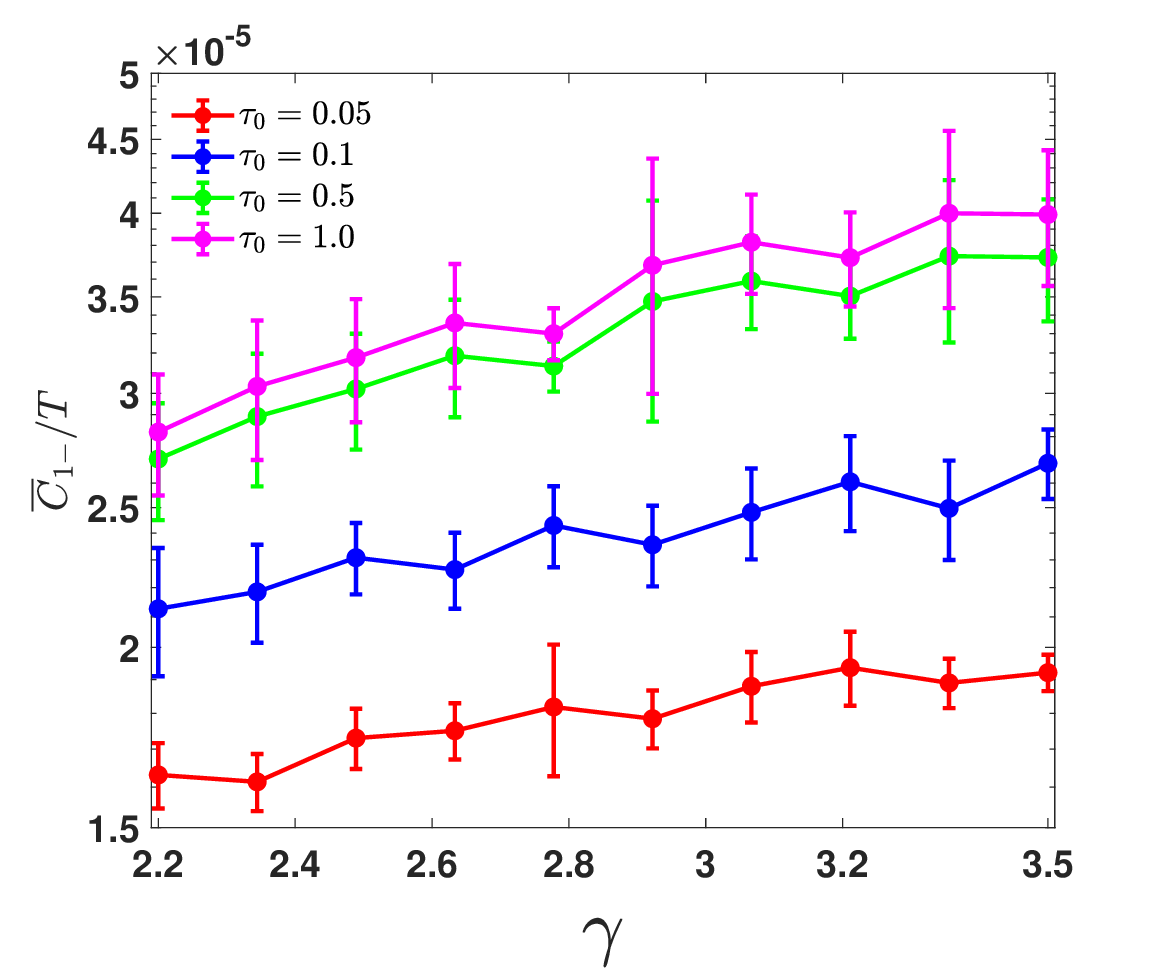}
    \caption{\textbf{Performance measure $\overline{C}_{1-}/T$ of the synchronized state of the down-link signal for the noisy perturbation versus the power law exponent $\gamma$ of the configuration model of the simplicial complex.} For each value of $\gamma$, the results are averaged over 10 independent realizations of the simplicial complex. The higher-order network topology is a configuration model of a random two-dimensional simplicial complex of $N_0=50$ nodes with the minimum generalized degree of nodes $m=2$. $\overline{C}_{1-}(T)$ is averaged over $T'\in[T-200,T+200]$ with $T=800$ for $\tau_0=0.05$ (red), $\tau_0=0.1$ (blue), $\tau_0=0.5$ (green), $\tau_0=1.0$ (magenta), and error bars give the standard deviation of numerically obtained values with 10 different noise sequences.}
    \label{fig_per1_down}
\end{figure}
\begin{figure}[!ht]
    \centering
    \includegraphics[width=1.0\linewidth]{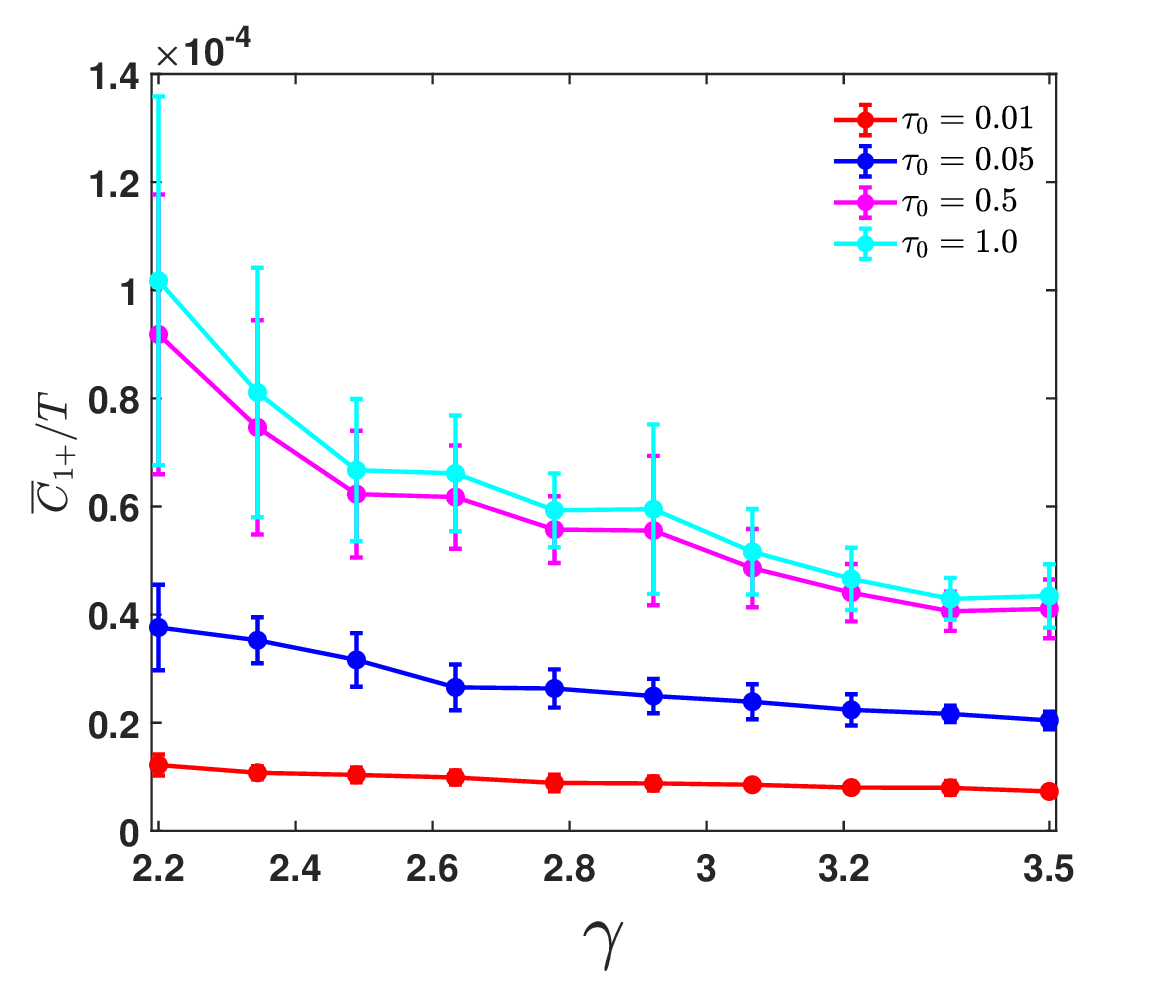}
    \caption{\textbf{Performance measure $\overline{C}_{1+}/T$ of the synchronized up-link signal under noisy perturbations as a function of the power-law exponent $\gamma$ of the configuration-model simplicial complex.} The higher-order network is constructed as a configuration model of a random two-dimensional simplicial complex with $N_0=50$ nodes and minimum generalized node degree $m=2$. The performance measure $\overline{C}_{1+}(T)$ is averaged over the time window $T' \in [T-200,T+200]$ with $T=800$. For each value of $\gamma$, the results are averaged over 10 independent realizations of the simplicial complex. Curves are shown for $\tau_0=0.01$ (red), $\tau_0=0.05$ (blue), $\tau_0=0.5$ (magenta), and $\tau_0=1.0$ (cyan). Error bars represent the standard deviation computed from simulations using 10 independent noise realizations.}
    \label{fig_per1_up}
\end{figure}
For each realization of the simplicial complex, the synchronized equilibrium is first obtained by integrating the higher-order Kuramoto dynamics (given by Eq. \eqref{eq:hokm}) until all transient dynamics have decayed. The corresponding fixed-point phase, denoted by $\phi_{0}$ is then used to construct the diagonal matrices $D_1,~D_2$ appearing in the linear response equations given by Eqs. \eqref{eq:delta_phi_minus}, \eqref{eq:delta_phi_plus}.

The noisy perturbations evolve according to the linearized Eqs. \eqref{eq:delta_phi_minus}, \eqref{eq:delta_phi_plus}.
The stochastic forcing is generated using the Ornstein--Uhlenbeck process

\begin{equation*}
\dot{\eta}
=
-\frac{\eta}{\tau_0}
+
\sqrt{\frac{2P_0^2}{\tau_0}}
\,\xi(t),
\end{equation*}

where $\xi(t)$ is Gaussian white noise satisfying

\[
\langle\xi_i(t)\rangle=0,
\qquad
\langle\xi_i(t)\xi_j(t')\rangle
=
\delta_{ij}\delta(t-t'),
\]

$P_0$ determines the noise amplitude, and $\tau_0$ denotes the correlation time. Throughout this subsection, we fix $P_0=0.01.$
The perturbation equations are integrated using the fourth-order Runge--Kutta method with time step
$dt=0.01.$
\\For each value of the scale-free exponent $\gamma_2$, ten independent realizations of the simplicial complex are generated. For every network realization, the perturbation equations are solved for ten independent realizations of the Ornstein--Uhlenbeck noise. The robustness of the synchronized down-link and up-link topological signals is quantified by the performance measures $\mathcal{C}_{1,-}(T)$ and $\mathcal{C}_{1,+}(T)$ introduced in Sec.~III. To eliminate transient effects, we compute the time-averaged quantities $\mathcal{C}_{1,\pm}(T)/T$ over the time window $600 \le t \le 1000,$
and subsequently average the results over all noise and network realizations.

Figures~\ref{fig_per1_down} and \ref{fig_per1_up} show the dependence of the averaged performance measures on the generalized degree exponent $\gamma_2$ for the down-link and up-link signals, respectively. As $\gamma_2$ increases, the generalized degree distribution becomes less heterogeneous, resulting in a contrasting response of the two projected topological signals. Specifically, the performance measure $\mathcal{C}_{1,-}$ increases with $\gamma_2$, indicating a progressive reduction in the robustness of the synchronized down-link signal. In contrast, $\mathcal{C}_{1,+}$ decreases with increasing $\gamma_2$, signifying an enhancement in the robustness of the synchronized up-link signal. Thus, increasing the homogeneity of the higher-order network produces opposite effects on the robustness of the two projected signals, revealing a distinct topology-dependent trade-off between the stability of lower- and higher-order synchronization. The error bars denote the standard deviation calculated over the independent simplicial-complex realizations.

\subsection{Robustness under box perturbations}

We next investigate the robustness of the synchronized topological signals against localized deterministic perturbations. In contrast to the stochastic perturbations considered in the previous subsection, here we employ the direct perturbation formulation developed in Sec.~III~B, in which perturbations are applied directly to the projected down-link and up-link dynamics.
\begin{figure}
    \centering
    \includegraphics[width=1.0\linewidth]{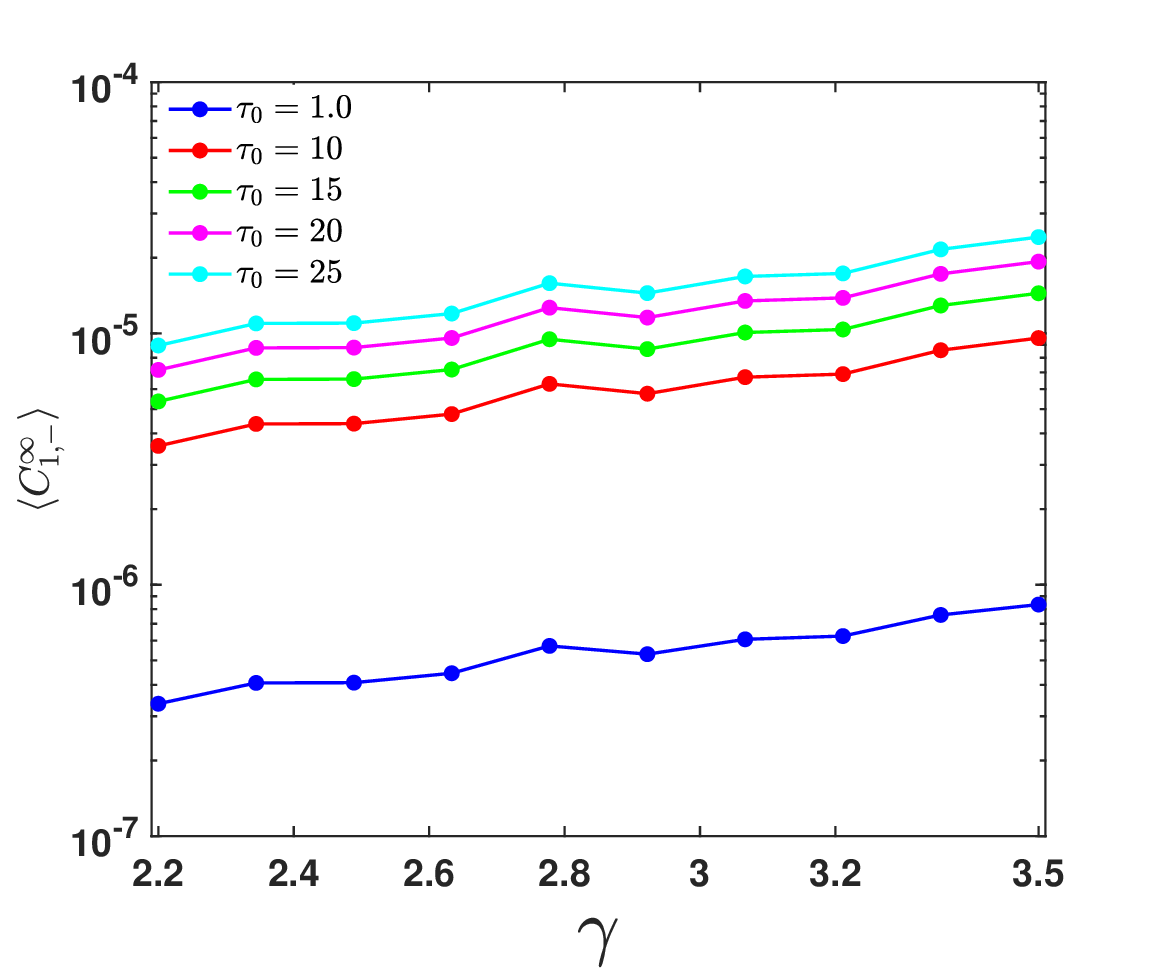}
    \caption{\textbf{Performance measure $\langle C_{1-}^{\infty}\rangle$ of the synchronized down-link signal under box perturbations as a function of the power-law exponent $\gamma$ of the configuration-model simplicial complex.} The higher-order network is generated using the configuration model for a random two-dimensional simplicial complex with $N_0=50$ nodes and minimum generalized node degree $m=2$. For each value of $\gamma$, the performance measure is averaged over 10 independent realizations of the simplicial complex. The curves correspond to $\tau_0=1.0$ (blue), $\tau_0=10.0$ (red), $\tau_0=15.0$ (green), $\tau_0=20.0$ (magenta), and $\tau_0=25.0$ (cyan).}
    \label{fig_per2_down}
\end{figure}
\begin{figure}
    \centering
    \includegraphics[width=1.0\linewidth]{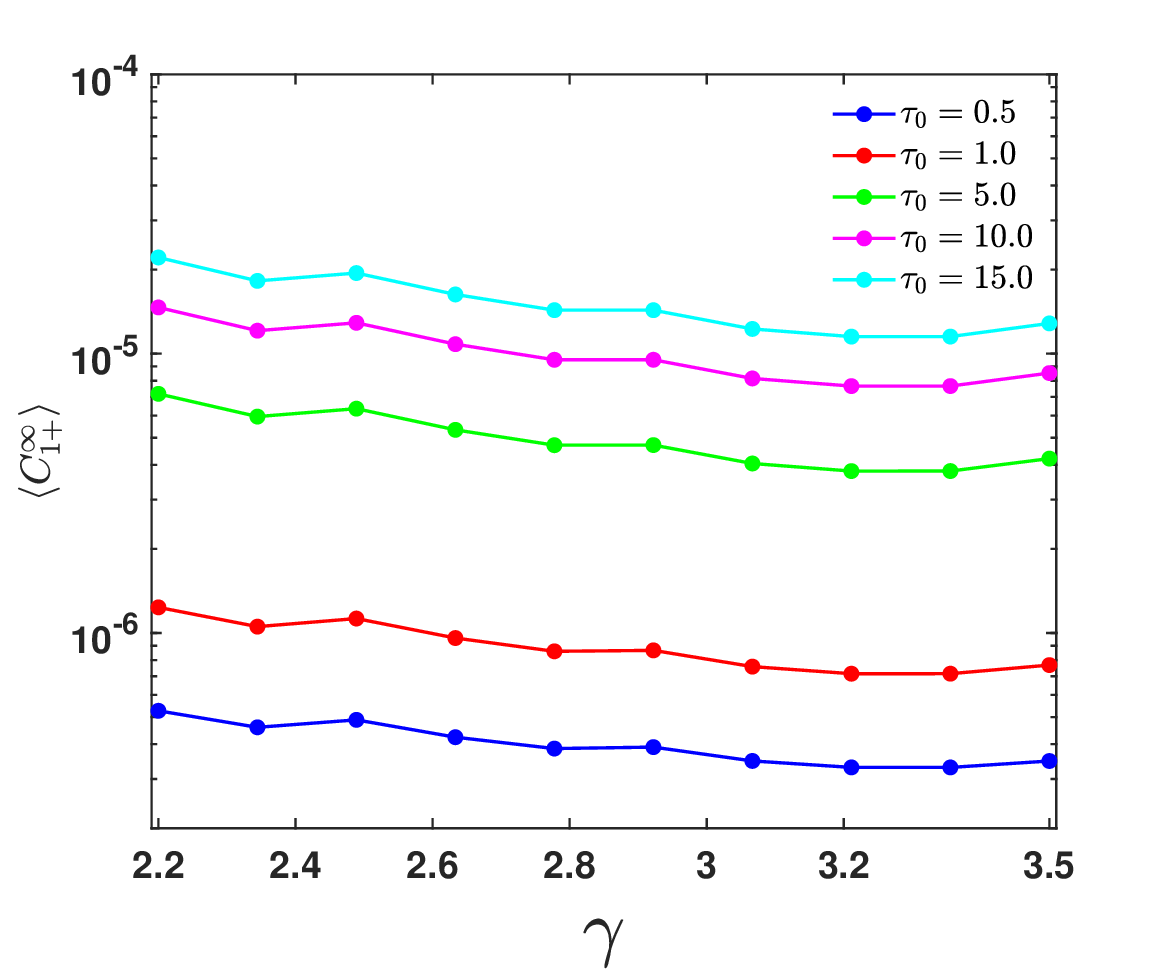}
    \caption{\textbf{Performance measure $\langle C_{1+}^{\infty}\rangle$ of the synchronized up-link signal under box perturbations as a function of the power-law exponent $\gamma$ of the configuration-model simplicial complex.} The higher-order network is constructed as a configuration model of a random two-dimensional simplicial complex with $N_0=50$ nodes and minimum generalized node degree $m=2$. For each value of $\gamma$, the results are averaged over 10 independent realizations of the simplicial complex. Curves are shown for $\tau_0=0.05$ (blue), $\tau_0=1.0$ (red), $\tau_0=5.0$ (green), $\tau_0=10.0$ (magenta), and $\tau_0=15.0$ (cyan).}
    \label{fig_per2_up}
\end{figure}
The perturbation dynamics are governed by Eqs. \eqref{eq:down_box_per}, \eqref{eq:up_box_per}.
The external perturbation is chosen to be a balanced box perturbation of finite duration. For each pair of simplices in the projected space, equal positive and negative perturbations of amplitude $P$ are applied simultaneously. Consequently, the perturbation vector is given by

\begin{equation*}
\delta\hat{\omega}_{\pm}(t)
=
\begin{cases}
P\left(\mathbf{e}_i-\mathbf{e}_j\right),
&
0\le t\le\tau_0,
\\[2mm]
\mathbf{0},
&
t>\tau_0,
\end{cases}
\end{equation*}

where $\mathbf{e}_i$ denotes the unit vector associated with the $i$th projected degree of freedom. The parameters of the box perturbation are fixed throughout this work as $
P=0.01.$ The perturbation equations are integrated using the fourth-order Runge--Kutta method with time step $
dt=0.01,$ up to the final integration time $T=80.$
\\ For each realization of the simplicial complex, the perturbation is applied successively to every distinct pair of projected variables. The corresponding performance measure is evaluated for each perturbation pair, and the resulting values are averaged over all possible pairs. This procedure removes any dependence on the particular location of the perturbation and provides a global measure of the robustness of the synchronized topological signals.

For every value of the generalized degree exponent $\gamma_2$, ten independent realizations of the simplicial complex are generated. The reported values of the robustness measures, $\mathcal{C}_{1,-}$ and $\mathcal{C}_{1,+}$, are obtained by averaging over these independent network realizations.

Figures~\ref{fig_per2_down} and \ref{fig_per2_up} show the dependence of the averaged performance measures on the generalized degree exponent $\gamma_2$ for the down-link and up-link signals, respectively. As $\gamma_2$ increases, the heterogeneity of the simplicial complex decreases, leading to a systematic and contrasting change in the robustness of the two synchronized projected topological signals. Consistent with the results obtained for noisy perturbations of the equilibrium edge-phase dynamics, the direct application of finite-duration box perturbations to the projected topological signals reveals the same opposite trends: increasing $\gamma_2$ enhances the robustness of the synchronized down-link signal, as indicated by the decrease in $\mathcal{C}_{1,-}$, while simultaneously reducing the robustness of the synchronized up-link signal, as reflected by the increase in $\mathcal{C}_{1,+}$. These results demonstrate that the contrasting dependence of down-link and up-link robustness on the heterogeneity of the higher-order network persists across fundamentally different perturbation protocols.
\par Taken together, the results obtained from the two distinct perturbation protocols reveal a consistent and robust trade-off between the resilience of the down-link and up-link synchronized topological signals. Increasing the generalized degree exponent $\gamma_2$, and hence reducing the heterogeneity of the higher-order network, systematically suppresses the robustness of the down-link signal while enhancing that of the up-link signal. Remarkably, this contrasting behavior persists irrespective of whether the perturbation is introduced as temporally correlated stochastic fluctuations in the equilibrium edge-phase dynamics or as deterministic finite-duration box perturbations applied directly to the projected topological signals. These findings demonstrate that the robustness of synchronization in higher-order networks is intrinsically dependent on the topological level at which the signal is defined. In particular, the same underlying simplicial topology can enhance the robustness of one type of topological signal while reducing that of another, highlighting a fundamental distinction between the resilience of lower- and higher-order synchronization.

\section{\label{conclusion}Conclusions}

In this work, we have investigated the robustness of synchronized topological signals in the higher-order Kuramoto model defined on the links of an oriented two-dimensional simplicial complex. In contrast to conventional Kuramoto synchronization, where phase coherence is naturally characterized at the node level, the edge phases in the higher-order Kuramoto model need not themselves become localized in a narrow phase interval. We therefore characterized phase-locked synchronization through the projected down-link and up-link topological signals.

We developed a linear response framework to quantify the response of these synchronized projected signals to external perturbations. Two complementary perturbation formulations were considered. First, perturbations were introduced into the equilibrium edge-phase dynamics and subsequently projected onto the down-link and up-link subspaces. Second, perturbations were applied directly to the projected topological signal dynamics. Both approaches lead to equivalent linear response equations governed by weighted Laplacian operators associated with the down-link and up-link dynamics. Based on these perturbation equations, we introduced performance measures to quantify the deviations of the down-link and up-link signals from their synchronized configurations.

Using random two-dimensional simplicial complexes generated through a configuration model with scale-free generalized degree distributions, we investigated how the robustness of synchronized topological signals depends on the heterogeneity of the higher-order network. We considered two distinct perturbation protocols: temporally correlated stochastic perturbations of the equilibrium edge-phase dynamics and finite-duration deterministic box perturbations applied directly to the projected topological signals. Despite their fundamentally different nature, both perturbation protocols produce the same qualitative dependence on the generalized degree exponent $\gamma_2$. As $\gamma_2$ increases and the heterogeneity of the simplicial complex decreases, the robustness of the down-link synchronized signal decreases, whereas the robustness of the up-link synchronized signal increases. Thus, the topology of the simplicial complex affects the robustness of lower- and higher-order synchronization in opposite ways. This result reveals a topology-dependent trade-off in the resilience of different types of synchronized topological signals: a network topology that favors the robustness of the down-link signal may simultaneously compromise the robustness of the up-link signal, and vice versa.

Our results highlight that robustness in higher-order dynamical systems cannot be characterized by considering only the underlying network topology or the edge dynamics in isolation. Instead, the robustness depends crucially on the topological level at which the dynamical signal is defined. The contrasting responses of the down-link and up-link signals demonstrate that higher-order structures provide distinct channels for the propagation and relaxation of perturbations, leading to qualitatively different robustness properties. The present framework, therefore, provides a basis for studying the interplay between higher-order topology, synchronization, and dynamical resilience beyond conventional node-based network models.

A natural direction for future work is to extend this framework from a single higher-order Kuramoto system to global topological synchronization of dynamical topological signals diffusively coupled through the Hodge Laplacians. In such a setting, dynamical variables defined on nodes, links, or higher-dimensional simplices can be of any finite dimension. This would allow the development of a generalized master-stability framework for topological signals and provide a systematic characterization of how the spectra of the Hodge Laplacians, including their nonzero, harmonic, and potentially weighted eigenmodes, control the stability and robustness of globally synchronized topological states. Such an extension could further reveal how higher-order network heterogeneity and topology-dependent spectral properties govern the propagation of perturbations across different topological dimensions, providing a unified framework for understanding synchronization and resilience in complex higher-order systems.

\section*{Data availability}

The data that support the findings of this study are available from the corresponding author upon reasonable request.

\appendix

\section{Numerical generation of a harmonic-component-free intrinsic frequency vector}
\label{app:hodge_projection}

Throughout this work, we assume that the intrinsic frequency vector has no harmonic component, i.e.,
\begin{equation}
\hat{\omega}_{h}=\mathbf{0}.
\end{equation}
This appendix describes the numerical procedure used to generate such a frequency vector from an arbitrary random vector.

We first generate a random oriented two-dimensional simplicial complex using the configuration model described in Ref.~\cite{courtney2016generalized}. Let $N_0$, $N_1$, and $N_2$ denote the numbers of nodes, links, and triangles, respectively. From the simplicial complex, we construct the node-link and link-triangle incidence matrices
\begin{equation*}
B_1 \in \mathbb{R}^{N_0 \times N_1},
\qquad
B_2 \in \mathbb{R}^{N_1 \times N_2}.
\end{equation*}

The zeroth- and second-order Hodge Laplacians are then computed as
\begin{equation*}
L_0=B_1B_1^{T},
\qquad
L_2=B_2^{T}B_2.
\end{equation*}

Using the Moore-Penrose pseudoinverses of these Laplacians, the orthogonal projection operators onto the curl, gradient, and harmonic subspaces are given by
\begin{align*}
P_{\mathrm{curl}}
&=
B_1^{T}L_0^{\dagger}B_1,\\
P_{\mathrm{grad}}
&=
B_2L_2^{\dagger}B_2^{T},\\
P_{\mathrm{har}}
&=
I_{N_1}
-
P_{\mathrm{curl}}
-
P_{\mathrm{grad}},
\end{align*}
where $L_0^{\dagger}$ and $L_2^{\dagger}$ denote the Moore-Penrose pseudoinverses of $L_0$ and $L_2$, respectively, and $I_{N_1}$ is the $N_1\times N_1$ identity matrix.

Next, an arbitrary intrinsic frequency vector
\begin{equation}
\hat{\omega}\in\mathbb{R}^{N_1}
\end{equation}
is generated by independently sampling each of its components from a prescribed probability distribution, such as a uniform or Gaussian distribution. The Hodge decomposition of $\hat{\omega}$ is then obtained by projecting it onto the three mutually orthogonal subspaces,
\begin{align*}
\hat{\omega}_{c}
&=
P_{\mathrm{curl}}\hat{\omega},\\
\hat{\omega}_{g}
&=
P_{\mathrm{grad}}\hat{\omega},\\
\hat{\omega}_{h}
&=
P_{\mathrm{har}}\hat{\omega}.
\end{align*}

Finally, the harmonic component is removed by updating the intrinsic frequency vector according to
\begin{equation*}
\hat{\omega}
\leftarrow
\hat{\omega}-\hat{\omega}_{h}.
\end{equation*}
Equivalently, the resulting frequency vector can be written as
\begin{equation*}
\hat{\omega}
=
\hat{\omega}_{c}
+
\hat{\omega}_{g},
\end{equation*}
which satisfies
\begin{equation*}
P_{\mathrm{har}}\hat{\omega}=\mathbf{0}.
\end{equation*}

The resulting intrinsic frequency vector therefore belongs entirely to the direct sum of the gradient and curl subspaces and is used throughout this work in all numerical simulations.

\bibliographystyle{apsrev4-2} 
\bibliography{reference}

\end{document}